\documentclass[aps,prl,reprint,superscriptaddress]{revtex4-2}
\usepackage{amsmath}
\usepackage{amssymb}
\usepackage{wallpaper}
\usepackage{graphicx}
\usepackage{dcolumn}
\usepackage{bm}
\usepackage[cal=cm]{mathalpha}
\usepackage{color}
\usepackage{multirow}
\usepackage{CJK}
\usepackage{mathptmx}
\usepackage{tabularx}
\usepackage{tikz-feynman}
\usepackage{ulem}
\usepackage[T1]{fontenc}
\usepackage[colorlinks,linkcolor=blue,anchorcolor=blue,citecolor=blue]{hyperref}
\begin{document}
\begin{CJK*}{UTF8}{gbsn}
\renewcommand\arraystretch{1.2}

\title{
Probing $0\nu\beta\beta$-decay nuclear matrix elements 
via a correlation with Gamow-Teller transitions}

\author{W. L. Lv
} 
\address{School of Physics and Astronomy, Shanghai Jiao Tong University, 
Key Laboratory for Particle Astrophysics and Cosmology (MoE), 
Shanghai 200240, China }
\address{Frontiers Science Center for Rare Isotopes, 
Lanzhou University, Lanzhou 730000, China}
\address{School of Nuclear Science and Technology, 
Lanzhou University, Lanzhou 730000, China}

\author{D. Castillo} 
\address{Departament de F\'{i}sica Qu\`{a}ntica i Astrof\'{i}sica, 
Universitat de Barcelona, 
08028 Barcelona, Spain}
\address{Institut de Ci\`{e}ncies del Cosmos, Universitat de Barcelona, 
08028 Barcelona, Spain}

\author{Y. F. Niu
} \email{niuyf@sjtu.edu.cn} 
\address{School of Physics and Astronomy, Shanghai Jiao Tong University, 
Key Laboratory for Particle Astrophysics and Cosmology (MoE), 
Shanghai 200240, China }
\address{Shanghai Key Laboratory for Particle Physics and Cosmology, 
Shanghai 200240, China}
\address{Frontiers Science Center for Rare Isotopes, Lanzhou University, 
Lanzhou 730000, China}
\address{School of Nuclear Science and Technology, Lanzhou University, 
Lanzhou 730000, China}

\author{J. Men\'{e}ndez} 
\address{Departament de F\'{i}sica Qu\`{a}ntica i Astrof\'{i}sica, 
Universitat de Barcelona, 
08028 Barcelona, Spain}
\address{Institut de Ci\`{e}ncies del Cosmos, Universitat de Barcelona, 
08028 Barcelona, Spain}

\date{\today}

\begin{abstract}
Nuclear matrix elements (NMEs) are essential for the study of neutrinoless double-beta ($0\nu\beta\beta$) decay, yet predictions from different nuclear many-body approaches vary significantly. We identify a linear correlation between the long-range $0\nu\beta\beta$-decay NMEs and the geometric mean of the non-energy-weighted Gamow-Teller (GT) strength sums for GT$^-$ transitions from the parent nucleus and that for GT$^+$ transitions from the daughter nucleus. The correlation is common to two distinct many-body approaches: the quasiparticle random phase approximation and the nuclear shell model. In addition, we find an analogous correlation for two-neutrino double-beta ($2\nu\beta\beta$) decay with inverse-energy-weighted GT strength sums. This correlation is consistent with the experimental $2\nu\beta\beta$-decay NME and GT strengths for $^{76}$Ge, supporting its validity. We further examine the sensitivity of the inferred $0\nu\beta\beta$-decay NMEs to the central values and uncertainties of the GT strength sums. Our results offer a practical way to connect experimentally accessible nuclear GT responses with $0\nu\beta\beta$-decay NMEs, and motivate more complete and precise GT$^-$ and GT$^+$ measurements in $\beta\beta$-decay nuclei.
\end{abstract}

\maketitle
\end{CJK*}

{\it Introduction.--}
Observation of neutrinoless double-beta ($0\nu\beta\beta$) decay 
can establish lepton-number violation and the Majorana nature of neutrinos, 
revealing physics beyond the standard model \cite{Avignone2008,Vergados2012,Ejiri2019,Agostini2023a}. 
Its half-life, together with neutrino oscillation data \cite{PDG2026}, 
will further constrain the absolute neutrino mass scale and resolve the neutrino mass hierarchy. 
Interpreting a measured $0\nu\beta\beta$-decay half-life in terms of neutrino properties 
requires reliable nuclear matrix elements (NMEs), 
which enter quadratically into the inverse decay half-life 
and directly affect the extracted effective Majorana neutrino mass.
However, NMEs obtained from different nuclear many-body approaches 
differ by up to a factor of three or more \cite{Engel2017,Yao2022}, 
resulting in substantial theoretical uncertainty.
This uncertainty limits both the assessment of the discovery potential of future experiments 
and the determination of the effective Majorana neutrino mass from half-life measurements.

An alternative approach to determining the $0\nu\beta\beta$-decay NMEs is to exploit their correlations with experimentally accessible observables.
Previous studies have reported correlations with $2\nu\beta\beta$-decay NMEs \cite{Horoi2022,Horoi2023,Horoi2026,Jokiniemi2023a,Lian2026}, 
double-Gamow-Teller (${\rm DGT}$) matrix elements \cite{Shimizu2018,Wang2024,Jokiniemi2023},
double-$\gamma$-decay ($\gamma\gamma$) matrix elements \cite{Jokiniemi2023,Romeo2022,Romeo2025}, 
heavy-ion collision observables \cite{Li2025}, 
and nucleon-nucleon scattering phase shifts \cite{Belley2026}.
Low-lying nuclear spectroscopy has also been investigated in this context \cite{Horoi2022,Horoi2023,Jiao2023,Zhang2026,Horoi2026}.
However, these correlations are limited by either the experimental inaccessibility of the relevant observables or their dependence on nuclear models and the nuclei considered. 
The ${\rm DGT}$ transition, $\gamma\gamma$ transition, and heavy-ion collision observables remain experimentally challenging to access, 
and the correlations with $2\nu\beta\beta$-decay NMEs and DGT transitions vary across models \cite{Jokiniemi2023,Jokiniemi2023a}. 
Robust correlations with accessible experimental observables are therefore particularly desirable.

Gamow-Teller (${\rm GT}$) transitions probe the nuclear spin-isospin response, 
which is relevant to the nuclear dynamics governing $0\nu\beta\beta$ decay. 
The corresponding GT strengths are experimentally accessible through well-established charge-exchange reactions \cite{Fujita2011,Frekers2018}.
Because of their connection to $0\nu\beta\beta$ decay, these transitions have been extensively measured in $0\nu\beta\beta$-decay candidates 
over the past decades, 
including GT$^-$ transitions in the parent nuclei
\cite{Anderson1985,Grewe2007,Madey1989,Puppe2011,Thies2012b,Thies2012a,Puppe2012,Frekers2016} 
and GT$^+$ transitions in the daughter nuclei \cite{Alford1990,Helmer1997,Rakers2004,Dohmann2008}. 
In fact, GT transitions are standard tests of $0\nu\beta\beta$-decay NME calculations, and they have revealed important insights in past \cite{Iwata2015,Iwata2016} and recent \cite{Li2026} studies.
Altogether, this motivates us to examine whether the corresponding GT strengths 
are correlated with the $0\nu\beta\beta$-decay NMEs 
and whether such correlations can provide experimental constraints on the NMEs.

In this letter, we address this question 
using two widely employed nuclear many-body approaches, 
the quasiparticle random phase approximation (QRPA) 
and the interacting shell model (ISM).
These approaches predict $0\nu\beta\beta$-decay NMEs that differ by approximately a factor of two \cite{Simkovic2008,Menendez2009,Castillo2025}, reflecting differences in their model spaces and treatments of many-body correlations. 
Using both approaches therefore provides a stringent test of the robustness of the identified correlation.  
We employ Bayesian regression to quantify the correlation and associated uncertainty.
The resulting relation is then combined with existing experimental data to constrain the NMEs.

{\it Methods.--}
We study the $0\nu\beta\beta$-decay NME for the standard 
light-neutrino-exchange mechanism 
and focus on the long-range NME, which is the dominant one and only depends on experimentally well-known hadron couplings \cite{Engel2017}. 
To identify observables that may correlate with $M^{0\nu}$, 
we consider its underlying nuclear structure dependence.
The numerator of $M^{0\nu}$ involves a sum of the products of $\beta^-$ and $\beta^+$ transition amplitudes from the initial and final nuclei to the intermediate nucleus,
while its denominator depends on the neutrino momentum transfer and the excitation energies of the intermediate nucleus. Since the momentum transfer is much larger than the excitation energies, the dependence on these energies is negligible, justifying the commonly used closure approximation \cite{Rodin2006,Senkov2013}.
Furthermore, because the GT term provides the main contribution, 
with a small Fermi term and a minor tensor term \cite{Simkovic1999,Menendez2018},
the transition amplitudes appearing in the numerator of $M^{0\nu}$ mainly arise from transitions dominated by the spin operator. In addition, previous work has indicated that the contributions to $0\nu\beta\beta$ decay from $1^+$ states are correlated with those of the sum of all other multipoles \cite{Jokiniemi2023}.
We therefore expect a correlation between $M^{0\nu}$ and 
the geometric mean of 
the summed GT$^-$ and GT$^+$ strengths 
\begin{equation}
  \mathcal{M}_{0}({\rm GT})
= \sqrt{ m_{0}^{i}({\rm GT}^{-}) \times m_{0}^{f}({\rm GT}^{+}) },
\end{equation}
where $m_{0}^{i(f)}=\sum_k B_k({\rm GT}^{-(+)})$ denotes the non-energy-weighted sum.
The GT strengths entering these sums are accessible experimentally through charge-exchange reactions.

By contrast, the $2\nu\beta\beta$-decay NME depends explicitly on the excitation energies of 
the intermediate states through the energy denominator \cite{Mayer1935} and 
is therefore particularly sensitive to the low-lying $1^+$ spectrum \cite{Civitarese1998,Caurier2012,Simkovic2018,Lv2022}.
We thus combine the inverse-energy-weighted sums for GT$^-$ and GT$^+$ strengths
\begin{equation}
  \mathcal{M}_{-1}({\rm GT})
= \sqrt{ m_{-1}^{i}({\rm GT}^{-}) \times m_{-1}^{f}({\rm GT}^{+}) },
\end{equation}
where $m_{-1}^{i(f)}=\sum_k B_k({\rm GT}^{-(+)}) / E_k^{i(f)}$ denotes 
the inverse-energy-weighted sum
and $E_k^{i}$ and $E_k^{f}$ are the excitation energies relative to 
the ground states of the parent and daughter nuclei, respectively.

We calculate the NMEs of $0\nu\beta\beta$ and $2\nu\beta\beta$ decays, 
together with the two geometric means  $\mathcal{M}_{0}({\rm GT})$ and $\mathcal{M}_{-1}({\rm GT})$, using both the Skyrme QRPA and ISM.
The Skyrme QRPA employs a single-particle space comprising all states within 60~MeV above and below the Fermi energy,
while its many-body correlations are restricted to the 1-particle-1-hole level. 
In contrast, the ISM is formulated in a restricted valence space outside an inert core
but includes correlations involving multiple particle-hole excitations.
For the QRPA calculations, we use 10 Skyrme interactions: 
SIII \cite{Beiner1975SII}, SGII \cite{VanGiai1981SGII}, 
SkM* \cite{Bartel1982SkMst}, SkP \cite{Dobaczewski1984}, 
SkI3 \cite{Reinhard1995SkI3}, SLy4 and SLy5 \cite{Chabanat1998SLy45}, 
SkO and SkO$'$ \cite{Reinhard1999SkO}, and SAMi \cite{RocaMaza2012SAMi}, 
together with both volume and surface pairing interactions \cite{Dobaczewski2002}. 
The isovector pairing strengths are adjusted to reproduce 
the experimental pairing gaps extracted from 
the three-point binding-energy formula \cite{Bender2000}. 
We perform two sets of calculations, 
with the isoscalar proton-neutron pairing either switched off 
or included with a strength taken as the average of 
the proton-proton and neutron-neutron isovector pairing strengths. 
The results cover the candidate nuclei 
$^{76}$Ge, $^{82}$Se, $^{128}$Te, and $^{130}$Te, 
yielding a total of 160 QRPA calculations. 
Further details of the implementation are given in Ref.~\cite{Lv2023}.

The ISM calculations \cite{Caurier1999,Brown2001,Caurier2005,Otsuka2020} 
are performed in the $pfg$ and $jj55$ valence spaces. 
In the $pfg$ space, which comprises the $1p_{3/2}$,  $1p_{1/2}$, $0f_{5/2}$, and $0g_{9/2}$ orbitals for neutrons and protons, we employ the JUN45 \cite{Honma2009}, 
GCN2850 \cite{Caurier2008}, JJ4BB \cite{Lisetskiy2004}, 
and RG.PROLATE \cite{Menendez2009_1} interactions for nuclei with $72<A<84$, 
including Ni, Zn, Ge, and Se isotopes. 
In the $jj55$ space, which involves the $1d_{5/2}$,  $1d_{3/2}$, $2s_{1/2}$, $0g_{7/2}$, and $0h_{11/2}$ neutron and proton orbitals, we use the GCN5082 \cite{Caurier2008} 
and QX5082 \cite{Qi2012} interactions for nuclei with $124<A<134$, 
including Sn, Te, and Xe isotopes. 
We include non-$\beta\beta$ emitters with nuclei structurally similar to those of interest to ensure sufficient data for the correlation study.
This yields a total of 72 ISM calculations.
The non-energy-weighted summed GT strengths $m_{0}({\rm GT}^{\mp})$ entering
$\mathcal{M}_0$ are calculated using the completeness relation, e.g.,
$ 
  m_{0}^{i}({\rm GT}^{-})
       = \langle 0^{+}_i | \hat{O}_{\rm GT}^{+} \cdot \hat{O}_{\rm GT}^{-} | 0^{+}_i \rangle.
$
The $1^{+}$ states entering $M^{2\nu}$ and $\mathcal{M}_{-1}$ 
are generated using the Lanczos strength-function method \cite{Caurier2005}, 
with iterations continued until convergence. 

Altogether, the QRPA and ISM results comprise 232 calculations 
spanning different nuclei, nuclear interactions, model spaces, 
and treatments of many-body correlations, 
allowing us to examine the robustness of the correlation discussed below.

\begin{figure}[t]
    \centering
    \includegraphics[width=0.49\textwidth]{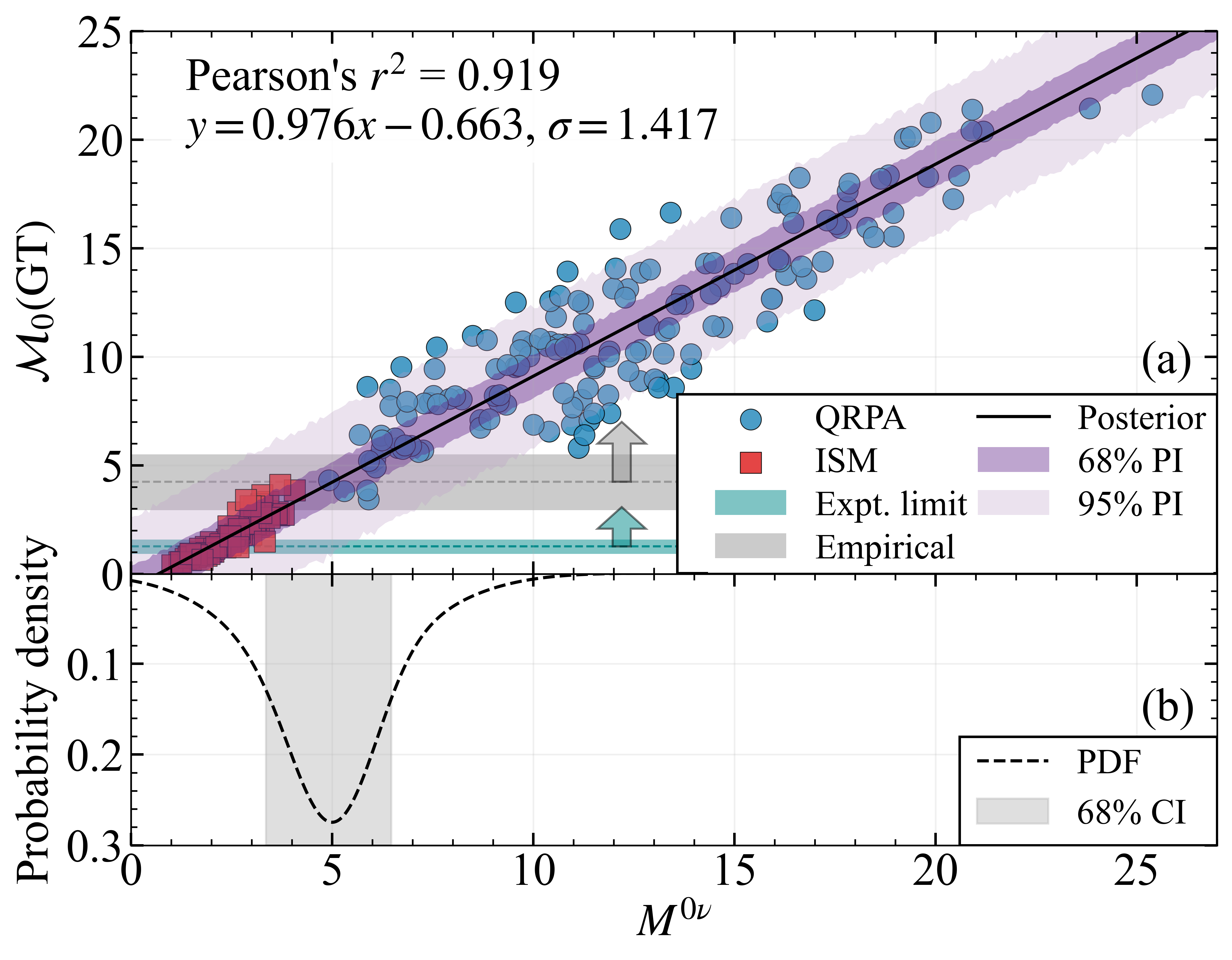}
    \caption{
    (a) Correlation between the geometric mean $\mathcal{M}_{0}({\rm GT})$ 
    and long-range $0\nu\beta\beta$-decay nuclear matrix element $M^{0\nu}$.
    The QRPA and ISM results are denoted by the blue circles and red squares, respectively.
    The posterior median is shown by the black solid line, 
    while the 68\% and 95\% predictive intervals (PI) are indicated by the dark- and light-purple bands.
    The green band indicates the experimental lower limit derived directly 
    from measurements of $^{76}$Ge \cite{Thies2012} and $^{76}$Se \cite{Grewe2008}.
    The gray band represents the range 
    obtained by assuming the ${\rm GT}^-$ strength in $^{76}$Ge exhausts $50\% \pm 10\%$ of the Ikeda sum rule.
    This estimate is combined with the experimental lower limit for $^{76}$Se \cite{Grewe2008}.
    (b) Posterior probability density function (PDF) of $M^{0\nu}$ obtained by 
    propagating the experimental constraint on $\mathcal{M}_{0}({\rm GT})$, including its uncertainty, 
    through the regression posterior. The 68\% credible interval (CI) is indicated by the vertical gray band.
    }
    \label{fig:1}
\end{figure}

{\it Results and discussions.--}
Figure~\ref{fig:1}(a) shows the QRPA and ISM results for 
the  geometric mean of 
the summed GT$^-$ and GT$^+$ strengths  $\mathcal{M}_{0}({\rm GT})$ 
and long-range $0\nu\beta\beta$-decay NMEs $M^{0\nu}$. 
Although the two approaches exhibit substantial differences in their $M^{0\nu}$ values,
their results follow a common linear trend, with $r^2=0.919$.
A grouped balanced Bayesian linear regression quantifies this correlation 
and provides the corresponding 68\% and 95\% predictive intervals, as depicted in panel (a).
Remarkably, the correlation persists across two distinct many-body approaches,
two mass regions, $72<A<84$ and $124<A<134$,
and different isovector and isoscalar pairing prescriptions in the QRPA calculations.
This demonstrates the robustness of the correlation between $\mathcal{M}_{0}({\rm GT})$ and $M^{0\nu}$.

The systematically smaller $0\nu\beta\beta$-decay NMEs obtained in the ISM 
than in the QRPA, observed in Fig.~\ref{fig:1}(a), 
is consistent with previous studies \cite{Menendez2009,Simkovic2008,Castillo2025}.
The restricted ISM valence space only partially exhausts the Ikeda sum rule,
yielding smaller $\mathcal{M}_{0}({\rm GT})$ values than in the QRPA, 
where the sum rule is fully exhausted.
The correlation found here therefore provides a natural connection 
between the lower summed GT strength and the correspondingly smaller $M^{0\nu}$ values in the ISM.
Nonetheless, the larger ISM $\mathcal{M}_0$ values overlap with the smaller QRPA ones.

Experimentally accessible GT strengths can be used to constrain the $0\nu\beta\beta$-decay NME. 
Charge-exchange measurements provide the low-lying GT$^-$ and GT$^+$ strengths 
from $^{76}$Ge and $^{76}$Se to $^{76}$As, respectively \cite{Thies2012,Grewe2008}, 
corresponding to the green band in Fig.~\ref{fig:1}(a). 
To account for the GT$^-$ strength beyond the measured energy range, 
we use the empirical estimate that approximately $50\% \pm 10\%$ of 
the Ikeda sum rule is exhausted \cite{Gaarde1983,Frekers2018,Douma2020}. 
Combining this estimate with the measured GT$^+$ strength gives the gray band. 
Propagating this empirical value through the regression posterior yields 
the probability density function of $M^{0\nu}$ shown in Fig.~\ref{fig:1}(b), 
with a median value and 68\% credible interval of $M^{0\nu}=4.95^{+1.52}_{-1.60}$.

\begin{figure}[t]
    \centering
    \includegraphics[width=0.49\textwidth]{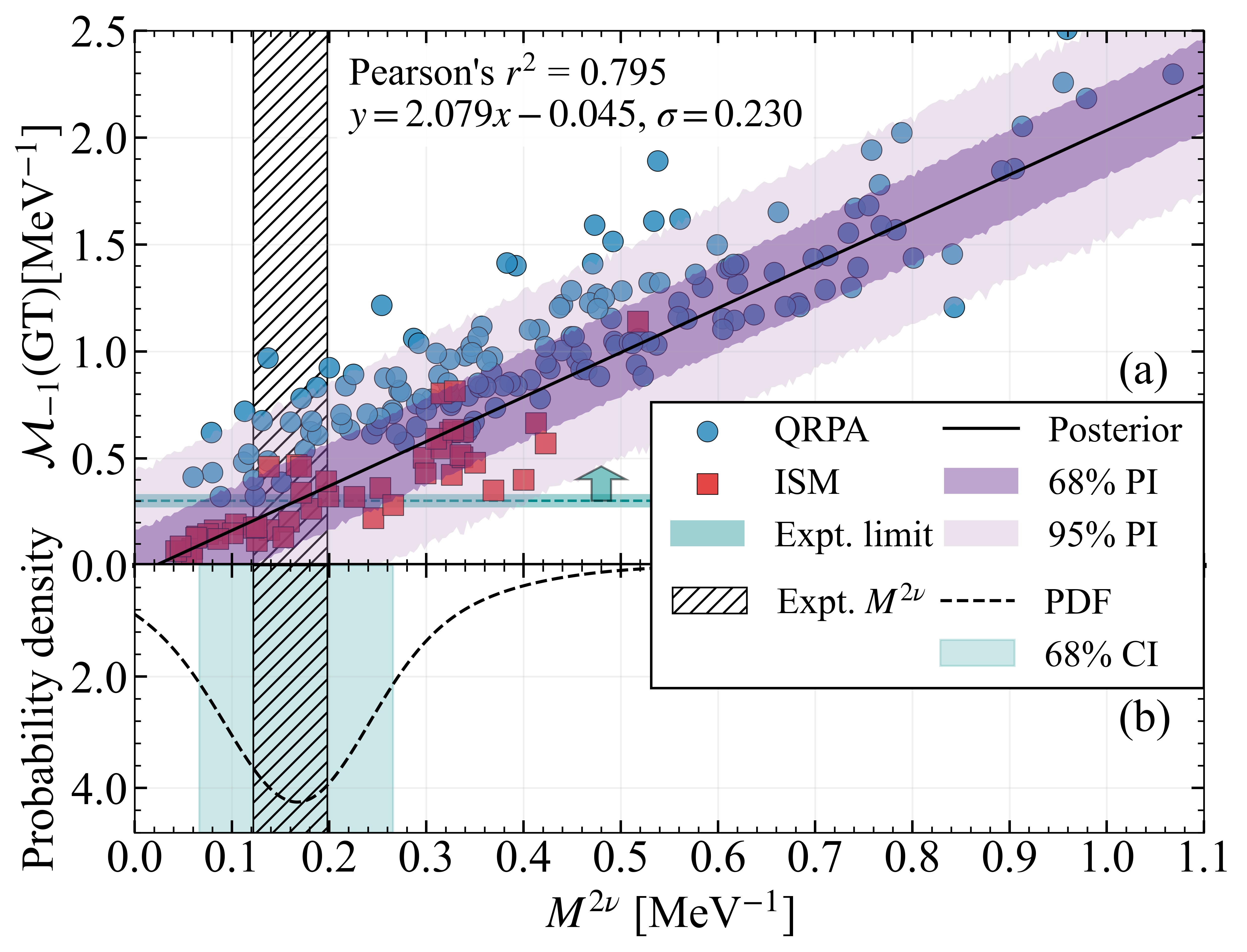}
    \caption{
    Same as Fig.~\ref{fig:1}, but for the correlation between the geometric mean $\mathcal{M}_{-1}({\rm GT})$ and the $2\nu\beta\beta$ nuclear matrix element $M^{2\nu}$. In addition, the experimental $M^{2\nu}$, extracted from the $^{76}$Ge $2\nu\beta\beta$-decay half-life \cite{Agostini2023} using $g_A=1.0\text{--}1.27$, is indicated by the black shaded region.
    }
    \label{fig:2}
\end{figure}

Figure~\ref{fig:2}(a) demonstrates a similar linear correlation between
the geometric mean of the inverse-energy-weighted sums of GT strengths $\mathcal{M}_{-1}({\rm GT})$, 
and the $2\nu\beta\beta$-decay NME $M^{2\nu}$. 
Also in this case the correlation is common to the QRPA and ISM.
The appearance of such a correlation in the $2\nu\beta\beta$-decay case 
provides an experimentally testable counterpart to the $M^{0\nu}$--$\mathcal{M}_{0}({\rm GT})$ relation.
We extract the experimental range of $M^{2\nu}$ from 
the $2\nu\beta\beta$-decay half-life of $^{76}$Ge \cite{Agostini2023}, 
using the usually adopted quenched value $g_A=1.0$ and the bare value $g_A=1.27$. 
On the other hand, we obtain the lower limit on $\mathcal{M}_{-1}({\rm GT})$
from measurements in $^{76}$Ge \cite{Thies2012} and $^{76}$Se \cite{Grewe2008}.
Because the inverse-energy weighting enhances the contribution from low-lying states, 
we expect that the experimental lower limit contains
the dominant contribution to $\mathcal{M}_{-1}({\rm GT})$.
Propagating the experimental constraint on $\mathcal{M}_{-1}({\rm GT})$ 
through the regression posterior yields the probability density function 
of $M^{2\nu}$ shown in Fig.~\ref{fig:2}(b), 
with a median value and 68\% credible interval of
$M^{2\nu}=0.167^{+0.099}_{-0.101}$~MeV$^{-1}$.
The experimental range of $M^{2\nu}$ lies around the posterior median 
and within the 68\% credible interval. 
The upper limit of the 95\% CI is 0.404~MeV$^{-1}$,
corresponding to $g_A=0.70$ and a quenching factor of $q=0.55$.
This interval is still consistent with the strong quenching
($q\sim0.6$) required by the ISM for $^{76}$Ge~\cite{Caurier2012,Castillo:2025wyr}.
This agreement provides an experimental validation of the correlation
and, in turn, supports its application to the $0\nu\beta\beta$-decay NME.

\begin{figure}[t]
    \centering
    \includegraphics[width=0.49\textwidth]{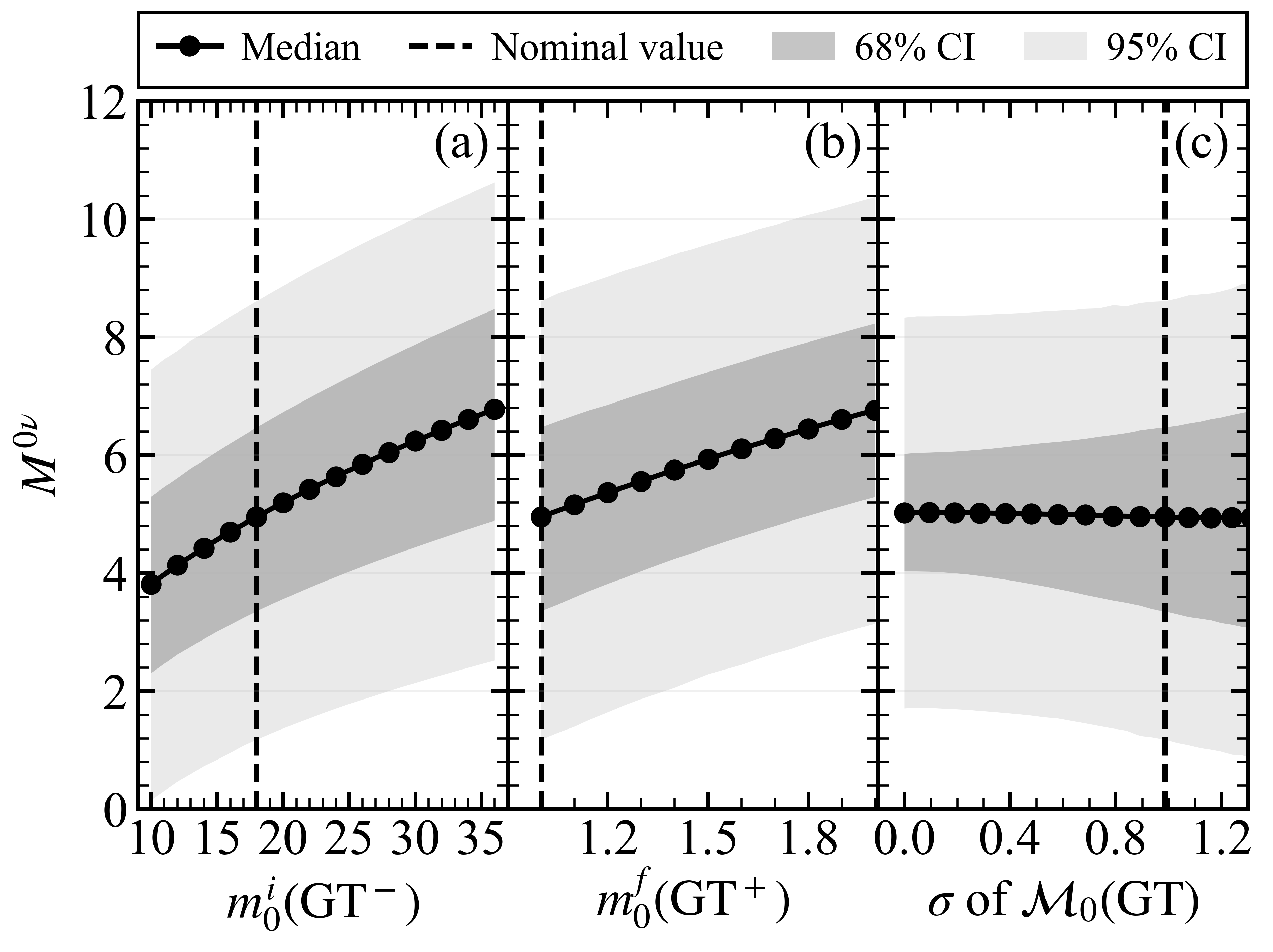}
    \caption{
    Sensitivity analysis of the inferred $M^{0\nu}$ based on its correlation with $\mathcal{M}_{0}({\rm GT})$.
    (a) Dependence on the central value of $m_0^i({\rm GT}^-)$, with $m_0^f({\rm GT}^+)$
    and both uncertainties fixed.
    (b) Same as panel (a) but for the central value of $m_0^f({\rm GT}^+)$.
    (c) Dependence on the uncertainty of $\mathcal{M}_{0}({\rm GT})$
    propagated from the uncertainties of $m_0^i({\rm GT}^-)$ and $m_0^f({\rm GT}^+)$, 
    with the central value of $\mathcal{M}$ fixed.
    The dark- and light-gray bands indicate the 68\% and 95\% credible intervals, respectively, accounting for empirically estimated uncertainty in $m_0^i({\rm GT}^-)$, the experimental uncertainty in $m_0^i({\rm GT}^+)$, and the uncertainty in the Bayesian regression.
    The vertical black dashed lines mark the nominal central values of the corresponding inputs in panels (a) and (b), and their nominal relative uncertainties in panel (c).
    }
    \label{fig:3}
\end{figure}

After establishing the correlation between $M^{0\nu}$ and $\mathcal{M}_{0}({\rm GT})$ 
and examining its consistency through the $2\nu\beta\beta$-decay case, 
we next investigate the sensitivity of the inferred $M^{0\nu}$ 
to the experimental inputs entering $\mathcal{M}_{0}({\rm GT})$, as shown in Fig.~\ref{fig:3}.
We adopt the nominal values $m_0^i({\rm GT}^-)=18\pm 3.6$ and $m_0^f({\rm GT}^+)=1.0\pm 0.4$.
The central value and uncertainty of the former correspond to 50\% and 10\%, respectively, of the Ikeda sum rule for $^{76}$Ge, which is 36, while the latter is based on the summed GT$^+$ strength from $^{76}$Se to excited states below 10 MeV in the intermediate nucleus \cite{Grewe2008}. 
The credible intervals for the inferred $M^{0\nu}$ account for both the empirical or experimental uncertainties in $m_0^{i/f}({\rm GT}^{-/+})$ and the uncertainty in the Bayesian regression.
Panels (a) and (b) vary the two central values separately, while panel (c) varies 
the propagated uncertainty of $\mathcal{M}_{0}({\rm GT})$.
As shown in panels (a) and (b), 
the inferred $M^{0\nu}$ is sensitive to the central values of both GT strengths. 
If the GT$^-$ strength in $^{76}$Ge exhausts the full Ikeda sum rule, 
the posterior median of NME increases to 6.78. 
A similar increase is obtained from the daughter-side GT$^+$ strength:
keeping $m_0^i({\rm GT}^-)=18$ and increasing $m_0^f({\rm GT}^+)$ to 1.4 gives a median $M^{0\nu}$ of about 5.75. 
This value of $m_0^f({\rm GT}^+)$ is suggested by Skyrme QRPA calculations with isoscalar pairing, 
in which the GT$^+$ strength below 10 MeV 
accounts for about 70\% of the total strength.
As shown in panel (c), the inferred NME becomes more precise 
as the experimental GT uncertainties are reduced. 
We take 20\% and 40\% as the nominal relative uncertainties for $m_0^i({\rm GT}^-)$ and $m_0^f({\rm GT}^+)$, respectively. 
Reducing both to 10\%, while keeping their central values fixed, 
narrows the 68\% credible interval of $M^{0\nu}$ to $[3.95, 6.10]$.
This result demonstrates the impact of improving the measurements of the GT strengths.
This is important for both the GT$^-$ leg up to very high energies, to test which fraction of the Ikeda sum rule is exhausted, and also for the GT$^+$ at least up to currently unexplored intermediate energies $\sim 20$~MeV, where most of the differences between theoretical predictions originate \cite{Gando2019,Jokiniemi2023b}.
In addition, reducing their uncertainties 
can substantially strengthen the experimental constraint on $M^{0\nu}$.

{\it Summary and perspectives.--}
In summary, we have identified a strong correlation
between experimentally accessible GT strengths 
and the long-range $0\nu\beta\beta$-decay NMEs 
that is common to the QRPA and ISM. 
Despite the substantial differences between the two many-body approaches,
the correlation between $M^{0\nu}$ and the non-energy-weighted sum 
of GT strengths remains consistent across different mass regions, 
nuclear interactions, and pairing prescriptions, 
allowing existing charge-exchange data to constrain $M^{0\nu}$. 
A similar correlation is found between $M^{2\nu}$ 
and the inverse-energy-weighted sum of GT strengths.
The experimental $M^{2\nu}$ and GT constraints are consistent with the predicted correlation, providing an experimental benchmark for its validity. 
The sensitivity analysis further quantifies 
how the inferred $M^{0\nu}$ depends on the central values 
and uncertainties of the summed GT strengths, 
highlighting the importance of improved experimental measurements.

These results show that experimentally accessible GT information 
can provide useful constraints on $\beta\beta$-decay NMEs. 
Precise GT$^-$ and GT$^+$ measurements up to high excitation energies
in candidate nuclei 
would enable more stringent constraints on $0\nu\beta\beta$-decay NMEs. 
Calculations with other many-body approaches would further test 
the robustness of the correlations identified here. 
Also, like in the correlations of $0\nu\beta\beta$- and $2\nu\beta\beta$-decay NMEs \cite{Jokiniemi2023,Lian2026} we plan to extend the correlation to the leading-order short-range $0\nu\beta\beta$-decay NME~\cite{Cirigliano2018,Cirigliano:2020dmx}, which would provide an even closer connection with the decay half-life.
Finally, a better understanding of GT$^-$ quenching~\cite{Gysbers2019} and its strength distribution
at high excitation energies is also important for 
reducing the uncertainty associated with the total GT$^-$ strength
and the fulfillment of the Ikeda sum rule.

{\it Acknowledgements.--}
W. L. L. and Y. F. N. thank Jiangming Yao for helpful discussions and acknowledge support from 
the National Natural Science Foundation of China under grant Nos. 12405135, 12447168, 12075104, 12447106, 
the ``Young Scientist Scheme'' of National Key Research and Development (R\&D) Program under grant No. 2021YFA1601500,
the Science and Technology Innovation Leading Talent Project of Gansu Province (25RCKA025), 
the Lingchuang Research Project of China National Nuclear Corporation (CNNC-LCKY-2024-082), 
and the Fundamental Research Funds for the Central Universities (lzujbky-2023-stlt01).
D. C. and J. M. acknowledge support from
MCIN/AEI/10.13039/501100011033 through the following grants: PID2023-147112NB-C22, PREP2023-002179 Doctoral Grant cofunded by FSE+ 2021--2027 and CEX2024-001451-M to the ``Unit of Excellence Mar\'{i}a de Maeztu 2025--2031'' award to the Institute of Cosmos Sciences. 
Additional support is provided by the Generalitat de Catalunya (AGAUR) through grant 2025 SGR 00478.

\bibliography{Refs}

\end{document}